\documentclass[fleqn,usenatbib]{generic}

\usepackage{newtxtext,newtxmath}
\usepackage{multirow}
\usepackage{enumitem}

\usepackage[T1]{fontenc}
\usepackage[normalem]{ulem} 
\usepackage{graphicx}	% Including figure files
\usepackage{amsmath}	% Advanced maths commands
\usepackage{multirow}
\newcommand{\mr}[1]{\multirow{2}{*}{#1}}

\title[Two mechanisms for radio pulsar emission]{Two distinct mechanisms for radio pulsar emission: observational evidence from Murriyang and MeerKAT}

\author[M. Cury\l{}o et al.]{
Ma\l{}gorzata Cury\l{}o,$^{1,2}$\thanks{E-mail: gosia.curylo@monash.edu}
Simon Johnston,$^{3}$
Ashley Bransgrove,$^{4,5}$
Eric Thrane,$^{1,2}$
Paul Lasky,$^{1,2}$
Yuri Levin,$^{1,6}$ 
\newauthor
Michael Kramer,$^{7}$ 
Andrew Zic,$^{2,3}$
N. D. Ramesh Bhat,$^{8}$
Jacob Cardinal Tremblay,$^{9,10}$
Valentina Di Marco,$^{2,11}$
\newauthor
Huanchen Hu,$^{12,13}$
Agastya Kapur,$^{14}$
Wenhua Ling,$^{3}$
Rami F. Mandow,$^{3,15}$
Saurav Mishra,$^{2,3,13}$
\newauthor
Daniel J. Reardon,$^{2,3,13}$
Sparrow Roch,$^{2,3,13}$
Karolina Ro\.{z}ko,$^{16}$
Christopher J. Russel,$^{14}$
Ryan M. Shannon,$^{2,13}$
\newauthor
Lei Zhang$^{17}$
\\ \\
$^{1}$School of Physics and Astronomy, Monash University, Clayton VIC 3800, Australia\\
$^{2}$OzGrav: The ARC Centre of Excellence for Gravitational Wave Discovery, Clayton VIC 3800, Australia\\
$^{3}$Australia Telescope National Facility, CSIRO, Space and Astronomy, PO Box 76, Epping, NSW 1710, Australia\\
$^{4}$Princeton Center for Theoretical Science, Princeton University, Princeton, NJ 08544, USA\\
$^{5}$Department of Astrophysical Sciences, Princeton University, Princeton, NJ 08544, USA\\
$^{6}$Physics Department and Columbia Astrophysics Laboratory, Columbia University, New York, New York 10027, USA\\
$^{7}$Max-Planck-Institut f{\"u}r Radioastronomie, Auf dem H{\"u}gel 69, D-53121 Bonn, Germany\\
$^{8}$ International Centre for Radio Astronomy Research, Curtin University, Bentley, WA 6102, Australia\\
$^{9}$ Max Planck Institute for Gravitational Physics (Albert Einstein Institute), 30167 Hannover, Germany\\
$^{10}$ Leibniz Universität Hannover, 30167 Hannover, Germany\\
$^{11}$ School of Physics, University of Melbourne, Parkville, VIC 3010, Australia \\
$^{12}$ Lohrmann Observatory, Technische Universit\"at Dresden, Mommsenstra\ss e 13, 01062 Dresden, Germany \\
$^{13}$ Centre for Astrophysics and Supercomputing, Swinburne University of Technology, Hawthorn, VIC, 3122, Australia\\
$^{14}$ CSIRO Scientific Computing, PO Box 76, Epping, 1710, NSW, Australia\\
$^{15}$ Department of Mathematics and Physical Sciences, Macquarie University, NSW 2109, Australia\\
$^{16}$ Janusz Gil Institute of Astronomy, University of Zielona G\'{o}ra, ul. Prof. Z. Szafrana 2, 65-516 Zielona G\'{o}ra, Poland\\
$^{17}$ School of Physics and Technology, Wuhan University, Wuhan 430072, China\\
}

\date{}
\begin{document}
\label{firstpage}
\pagerange{\pageref{firstpage}--\pageref{lastpage}}
\maketitle

\begin{abstract}
After decades of studies, the mechanisms responsible for coherent radio emission from pulsars remain poorly understood. Recent observations and theoretical considerations suggest that there are at least two distinct regions producing radio waves: above the polar cap and beyond the light cylinder near the current sheet where gamma rays are produced. Here, we analyse phase- and frequency-resolved polarimetric and spectral data from a sample of 53 millisecond pulsars to identify separate profile components originating from the polar cap and from beyond the light cylinder. We show that spectral indices and linear polarisation fractions of the polar cap components resemble those of the general pulsar population, whereas for the light cylinder components both properties are characterised by much wider, possibly bimodal distributions. In particular, we find strong correlation of luminosity and spectral index of the light cylinder components with the magnetic field strength at the light cylinder, which is not observed for the polar cap components. We argue that these differences are indicative of two distinct emission mechanisms and discuss them in the context of numerical simulations of pulsar magnetospheres. 
\end{abstract}

\nokeywords
%\begin{keywords}
%pulsars: general
%\end{keywords}

%%%%%%%%%%%%%%%%%%%%%%%%%%%%%%%%%%%%%%%%%%%%%%%%%%

%%%%%%%%%%%%%%%%% BODY OF PAPER %%%%%%%%%%%%%%%%%%

\section{Introduction}
Pulsar emission spans the electromagnetic spectrum from radio to gamma-rays, yet both the mechanisms for producing the radiation and the locations of the emission remain debated. In the most widely accepted picture, radio emission originates above the polar cap (PC) on open magnetic field lines, whereas high energy emission is produced in the equatorial current sheet beyond the light cylinder (LC; \citealp{Lyubarski96, Chen14, Philippov18, Philippov22, Contopoulos26}). While global kinetic simulations of pulsar magnetospheres consistently reproduce gamma-ray emission from the outer magnetosphere, in agreement with \textit{Fermi} observations \citep{Smith23}, the origin of the coherent radio emission, and the overwhelming diversity of its observed properties remains puzzling \citep{Philippov22}. 

Recent theoretical work, however, has provided important clues. Simulations of electron-positron pair discharges demonstrate a mechanism by which coherent radio waves can be generated above the polar cap \citep{Philippov20}. It has been proposed that the collisions of plasmoids in the fragmented current sheet beyond the LC can be another source of coherent radio emission which then should be in phase with the gamma-rays \citep{Lyubarsky19,Philippov19}. Recent numerical simulations have indeed confirmed this mechanism of radio wave production and revealed additional potential emission sites in the outer magnetosphere \citep{Bransgrove23}. 

Observational evidence for radio emission beyond the light cylinder was recently presented by \cite{Kramer25}. They showed that 39\% of millisecond pulsars (MSPs; 75 out of 194) have profiles with disjoint components, compared to only 3.4\% of slow pulsars (51 of 1492), in which such components are most likely interpulses, i.e., emission from the opposite magnetic pole. 
Millisecond pulsars with disjoint components are also more often detected in gamma-rays than those with contiguous profiles (69\% vs 24\%). \cite{Kramer25} argued that radio components aligned with gamma-ray peaks originate near the current sheet beyond the light cylinder.
We refer to these as ``the LC components.''
The remaining components are sourced as in the standard picture above the polar cap.
We refer to these as ``the PC components.'' 

Several global properties of the LC components were noted in \cite{Kramer25}. They tend to be highly polarised with flat position angle swings that cannot be explained by the rotating vector model. 
Moreover, MSPs with LC components have on-average faster spin periods and higher spin-down luminosities than MSPs without LC components. 
Finally, the viewing geometry provides a natural explanation for the observed relation between radio and gamma-ray emission \citep{Petri24,Kramer25}. It governs the phase separation between the peaks and the visibility of individual components, consistent with the LC radio emission originating in the current sheet alongside the gamma rays. \\
\indent In this paper we compare the phase- and frequency-resolved polarimetric and spectral properties of the presumed PC and LC components using MSPs observed by the Parkes Pulsar Timing Array (PPTA) and the MeerKAT Pulsar Timing Array (MPTA). This is the first time these two types of components are studied in detail individually. This yields insights into the different mechanisms powering the LC and PC emission. The remainder of this paper is organised as follows. Section~\ref{sec:observations} describes the observational data used in our analysis. Section~\ref{sec:methods} outlines how the components are classified and how their spectral and polarimetric properties are measured. Our results are presented in Section~\ref{sec:results}, and discussed in Section~\ref{sec:discussion} and Section~\ref{sec:challenges}. We summarise our conclusions in Section~\ref{sec:conclusions}. 
 
\section{Observations}\label{sec:observations}
Our sample consists of a selection of pulsars listed in \cite{Kramer25}, where we retain only those in which the gamma-aligned (LC) and misaligned (PC) components can be clearly identified. We focus on three groups. The first one contains pulsars in which both LC and PC components are present (Table~A2 in \citealp{Kramer25}), so that their properties can be compared unambiguously within the same pulsar. The second and third contain pulsars with only LC or only PC emission, which we use to probe the differences at the population level. Applying these criteria to the 35 pulsars observed by the PPTA \citep{Zic23} and 84 pulsars from the MPTA \citep{Miles25}, we select 18 and 39 pulsars, respectively. Note that most of the pulsars observed by PPTA are also covered by MeerKAT. We further extend the sample with 14 pulsars from \cite{Spiewak22}. These were observed only a few times each, compared with $\sim$150 epochs per pulsar in the PTA datasets, but they substantially enlarge the sample for population level analysis. The full sample is listed in Table~\ref{tab:psr_table}. In total, we have 16 pulsars with only PC emission, 11 with only LC, and 26 pulsars having both types of components. 

The MSP observations carried out as part of the pulsar timing array campaigns by the PPTA and MPTA cover a total data span of approximately 6 years (between 2019 and 2026). Observations from \cite{Spiewak22} were taken between 2019 and 2021 as part of the MeerTime project.
The frequency coverage of MeerKAT observations is 865~MHz--1712~MHz and PPTA observations with Murriyang cover 704~MHz--4032~MHz, while MeerKAT is some six times more sensitive. Flux and polarisation calibration for the PPTA and MPTA observations differ but give consistent results (for details see \citealp{Bailes20,Hobbs20,Serylak21,Zic23}). 
The main difference lies in the use of noise diodes. They are used for flux calibration for the PPTA. For MeerKAT, polarisation calibration is obtained during interferometric phase up of the array \citep{Serylak21}, and flux calibration is done using the radiometer equation \citep{Posselt23, Gitika23}.  

\begin{figure}
\centering
\includegraphics[width=\columnwidth]{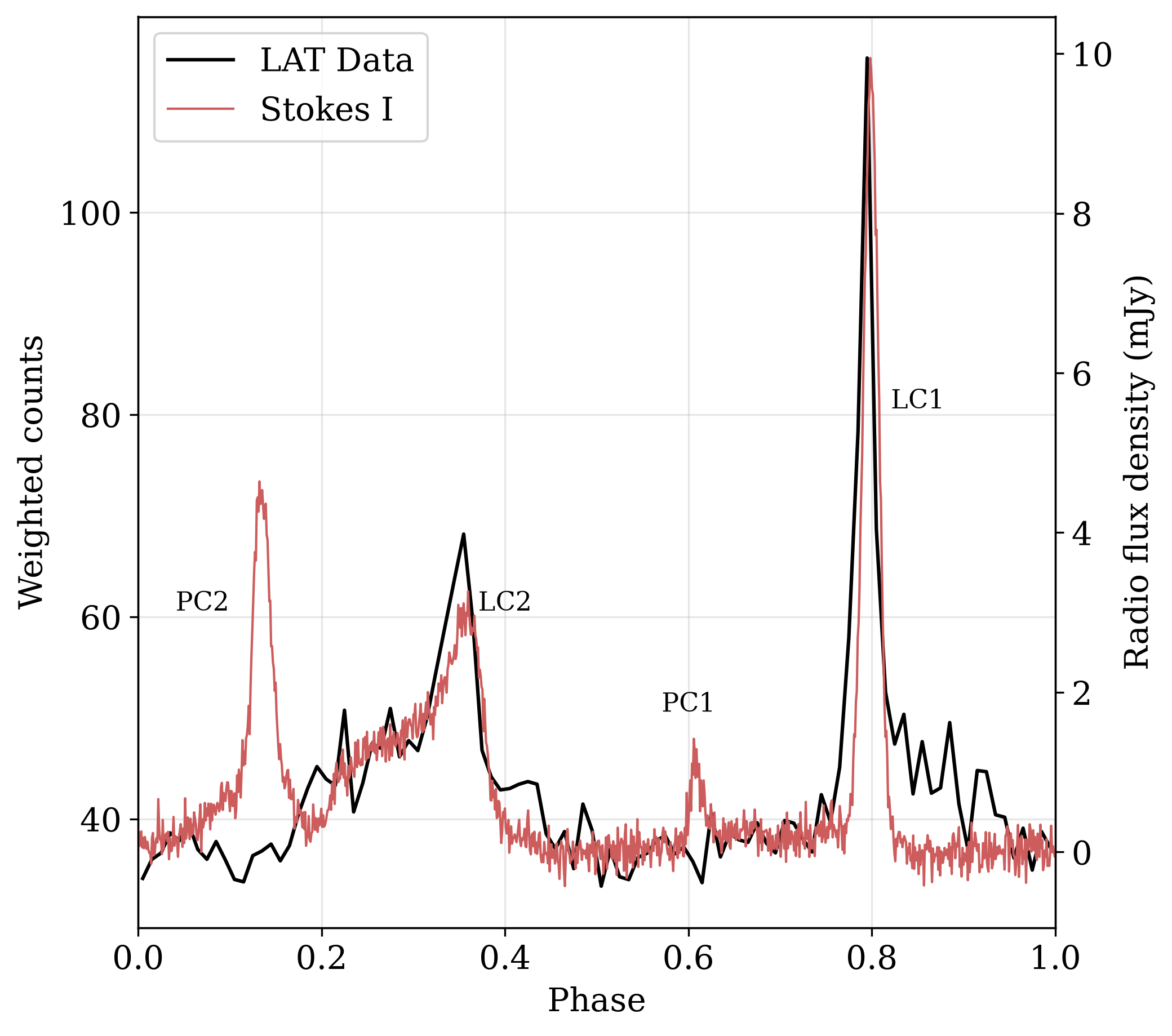}
\caption{Phase-aligned radio (red) and gamma-ray (black) profiles for PSR~J1959+2048. PC1 and PC2 indicate components associated with PC emission. LC1 and LC2 are the components associated with LC emission.}
\label{fig:align}
\end{figure}

\section{METHODS}\label{sec:methods}
We treat the disjoint components of each pulsar separately. Following \cite{Kramer25}, a radio component that coincides in phase with gamma-ray emission is labelled LC, whereas a component with no gamma-ray counterpart is labelled PC. The phase window of each component is selected manually, with radio/gamma-ray alignment taken from \cite{Kramer25} and \cite{Smith23}. An example of the radio and gamma-ray profile alignment for PSR J1959+2048 is shown in Figure~\ref{fig:align}, where each of the components is marked for clarity. 
 
We concentrate on two groups of observables: spectral indices and frequency-resolved polarisation fractions, as they encode information about the emitted energy distribution and propagation effects linked to the specific emission region. Polarisation fractions are calculated from wideband polarimetric portraits constructed with the method from \cite{Curylo26}. For the PPTA pulsars we use the portraits already published in that work; for the MPTA pulsars we build new portraits following the same procedure. In all cases, every observation is corrected for dispersion and rotation measures. For this analysis, the portraits are averaged to eight frequency channels, with 1024 phase bins. 

Since scintillation introduces variations in the flux density of an MSP from epoch to epoch, we measure flux densities in each observation (also reduced to eight frequency channels) separately and average over epoch afterwards, as in \cite{Curylo26}. For every channel and phase bin, we compute the mean flux density over all epochs and the standard error of this mean via
\begin{equation}
\sigma_S = \frac{S_{\rm RMS}}{\sqrt{N_{\rm obs}-1}},
\end{equation}
where $S_{\rm RMS}$ is the root-mean-square deviation of the individual measurements from the mean and $N_{\rm obs}$ is the number of observations. The uncertainty therefore includes the epoch-to-epoch variability due to scintillation in addition to radiometer noise. 

The spectrum of a component is formed by averaging the flux density over the bins in its phase window, first within each observation and then across epochs. We only use frequency channels with at least five contributing observations, and fit each spectrum with a single power law:
\begin{equation}
S(\nu) = S_{1400}\left(\frac{\nu}{1400\,{\rm MHz}}\right)^{\alpha},
\end{equation}
where $S_{1400}$ is the flux density at 1400~MHz and $\alpha$ is the spectral index. A fit for $\alpha$ is performed by weighted least squares in linear flux-density space. Phase-resolved values of $\alpha$ are obtained in the same way for every phase bin with at least six usable frequency channels. 

We define the fraction of the period-averaged flux density at 1.4~GHz contributed by each component, $i$, as:
\begin{equation}
    S_i=S_{i,1400}\times N_{i, \rm bin}/N_{\rm tbin},
\end{equation}
where $S_{\rm i,1400}$ is the flux density estimated from each component's power law fit and $N_{\rm bin}$ and $N_{\rm tbin}=1024$ are the number of phase bins the given component occupies and the total number of bins, respectively. 
Pseudo-luminosity is calculated per component class, i.e. as a sum over all components of a given class (PC or LC) in each pulsar:
\begin{equation}
    L_P = \sum_i S_i \cdot d^2,
\end{equation}
where $d$ is the pulsar distance (based on the dispersion measure; \citealp{Yao17}).

For each component and frequency channel, we compute the fractions of linear, circular and absolute circular polarisations using the definitions of \cite{Oswald23} implemented in \cite{Curylo26}, as they are robust to jumps in the position angle and the change of sense of Stokes $V$. In this approach, the polarised intensities are computed and corrected for noise bias in each phase bin before being summed over the component: 
\begin{equation}
\bar{l} = \frac{\Sigma L_{\rm corr}}{\Sigma I}, \qquad
\bar{v} = \frac{\Sigma V}{\Sigma I}, \qquad
|\bar{v}| = \frac{\Sigma |V|_{\rm corr}}{\Sigma I},
\end{equation}
where the sums run over the number of bins of the component windows in which the total intensity exceeds 3 times the off-pulse noise in that channel. The linear polarisation in each bin is debiased following \cite{Muller17}. For the absolute circular polarisation we subtract the mean of the half-normal distribution expected for pure noise \citep{Oswald23}.
The uncertainty of $\bar{l}$ is based on the off-pulse root-mean-square of the debiased linear polarisation, as recommended by \citet{Muller17}, while those of $\bar{v}$ and $|\bar{v}|$ are based on the off-pulse root-mean-square of Stokes $V$.

Because the polarisation fractions of the individual components evolve significantly with frequency, band-averaged values can be misleading. To present and compare this evolution in a compact form, we average the portraits from eight to four frequency channels. 
Finally, we calculate the magnetic field strength at the light cylinder, $B_{\rm LC}$, assuming a purely dipolar field via:
\begin{equation}
\begin{split}
B_{\rm LC} &= \left(\frac{3\dot{E}}{2\,c\,R_{\rm LC}^2}\right)^{1/2}
            = \left(\frac{24\pi^4 I \dot{P}}{c^3 P^5}\right)^{1/2} \\
           &\simeq 9.3\times10^{5}\,{\rm G}
            \left(\frac{P}{1\,{\rm ms}}\right)^{-5/2}
            \left(\frac{\dot{P}}{10^{-20}}\right)^{1/2},
\end{split}
\label{eq:blc}
\end{equation}
where $P$ is the spin period, $\dot{E} = 4\pi^2 I \dot{P}/P^3$ is the spin-down energy loss rate, $R_{\rm LC} = cP/2\pi$ is the light-cylinder radius, and assuming a moment of inertia of $I = 10^{45}$\,g\,cm$^{2}$.

\section{Results}\label{sec:results}

\subsection{Spectral index measurements}\label{sec:spectra_results}

The spectra of most profile components are well described by a power law. For pulsars observed by both telescopes, the measured spectral indices agree to within $\pm$0.1--0.2, excluding a few components with uncertain or unmeasurable spectral indices which we discuss in Appendix~\ref{app:app1}. The median absolute difference is $|\Delta \alpha| = 0.13$. Small discrepancies are expected given the differences in telescope sensitivity, flux-calibration method, observing bandwidth and time-variable interstellar scintillation. The measured spectral indices for each component are listed in Table~\ref{tab:psr_table}.

We observe that pulsars which have both types of components fall in two distinct groups: in one, LC components have flatter spectra than their PC counterparts; in the other, they have steeper spectra. Only four pulsars have components with similar spectra. 
Notably, in nearly all pulsars with steeper LC components, the LC component is also brighter than its PC counterpart. Across our whole sample we find nine such LC-dominated pulsars (in all other cases the LC components are fainter). In Section~\ref{sec:peculiar} we show that these nine pulsars also share similar polarimetric and spectral properties, and therefore form a special subgroup.

\begin{figure}
\centering
\includegraphics[width=\columnwidth]{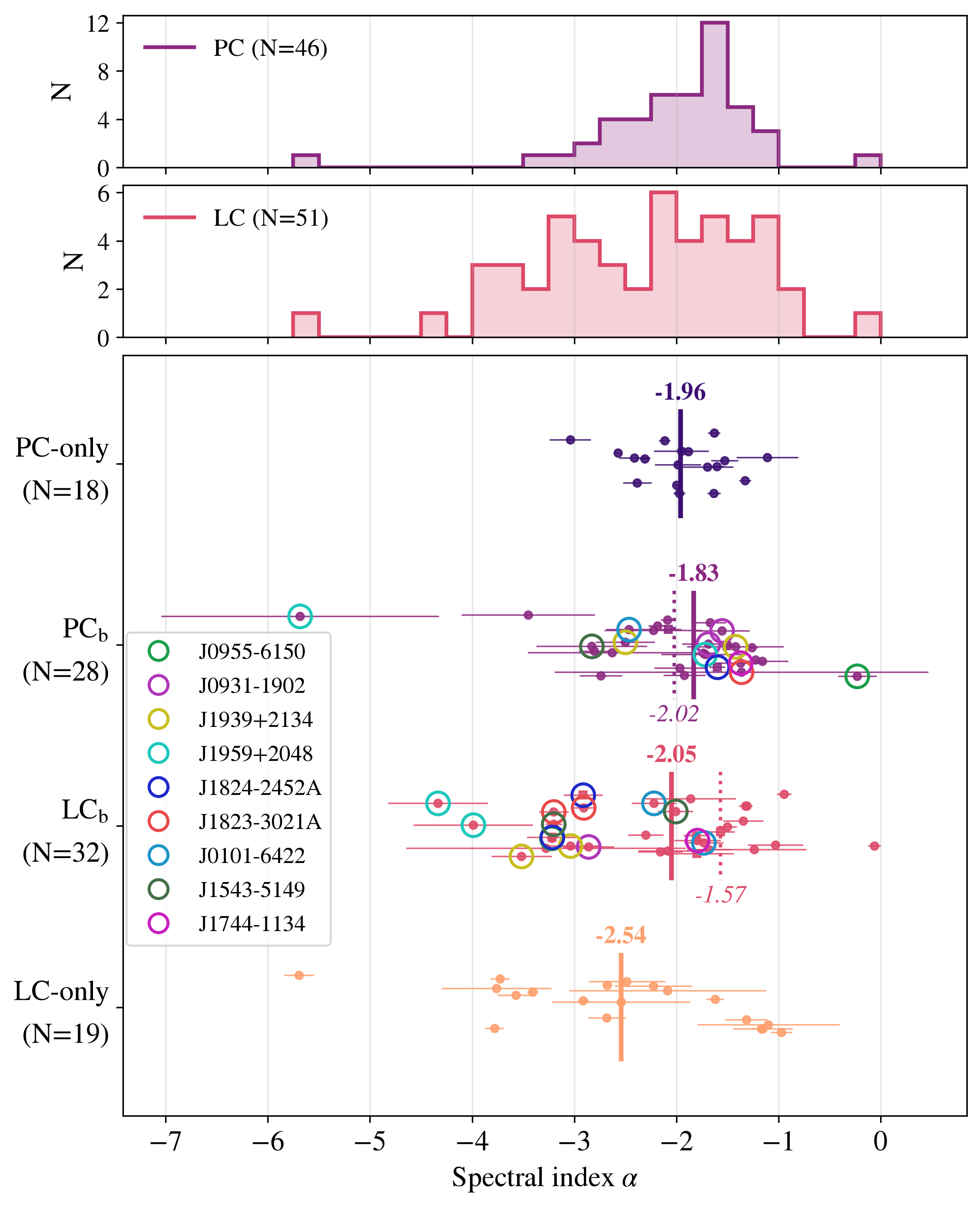}
\caption{Spectral indices measured for all components separately divided into four groups: two groups where only one type of emission is present (PC-only and LC-only), and two groups where both types are present within a single pulsar with each component reported separately ($\rm PC_b$ and $\rm LC_b)$. Pulsars with distinctive properties (see text for discussion) are marked with circles. The vertical lines show the median value in each group: solid accounts for all pulsars, while dotted is calculated after excluding the circled ones. The top two panels show histograms of the overall $\alpha$ distributions of PC and LC components. $N$ denotes the number of components in each group. }
\label{fig:alpha_all}
\end{figure}

Figure~\ref{fig:alpha_all} shows the spectral indices measured for all the pulsars listed in Table~\ref{tab:psr_table} for each of their components separately. For simplicity, we feature mostly MPTA measurements,\footnote{We use PPTA measurements instead for three pulsars: PSR J1741+1351, PSR J2051-0827 and PSR J1824-2452A due to their measurements being unreliable in the MPTA dataset.}, but as discussed earlier, the two telescopes yield consistent values. The sample is divided into four groups according to the component type
and to whether the pulsar shows one or both types of emission (see Table~\ref{tab:groups}). We mark these nine LC-dominated pulsars with circles.    

\begin{table}
\centering
\caption{Component groups used in this work. Subscript b stands for ``both''. }
\label{tab:groups}
\begin{tabular}{lcc}
\hline
                         & PC component      & LC component      \\
\hline
Pulsar with one type only & PC-only           & LC-only           \\
Pulsar with PC and LC     & $\mathrm{PC_b}$   & $\mathrm{LC_b}$   \\
\hline
\end{tabular}
\end{table}

The median spectral index in each group is marked with vertical lines. The solid lines show the median calculated using all of the pulsars while the dotted lines show the median calculated after excluding the nine LC-dominated pulsars. The histograms in the top panels of Figure~\ref{fig:alpha_all} show the distributions of all PC components (PC-only and $\rm PC_b$ combined) and all LC components (LC-only and $\rm LC_b$ combined).   

The median spectral index of PC components is $-1.96$ for the PC-only group, and $-1.83$ for the $\rm PC_b$ group ($-2.02$ after excluding circled pulsars). These values are consistent with those of general pulsar population \citep{Gitika23, Karastergiou24}. 

\begin{figure*}
\centering
\includegraphics[scale=0.45]{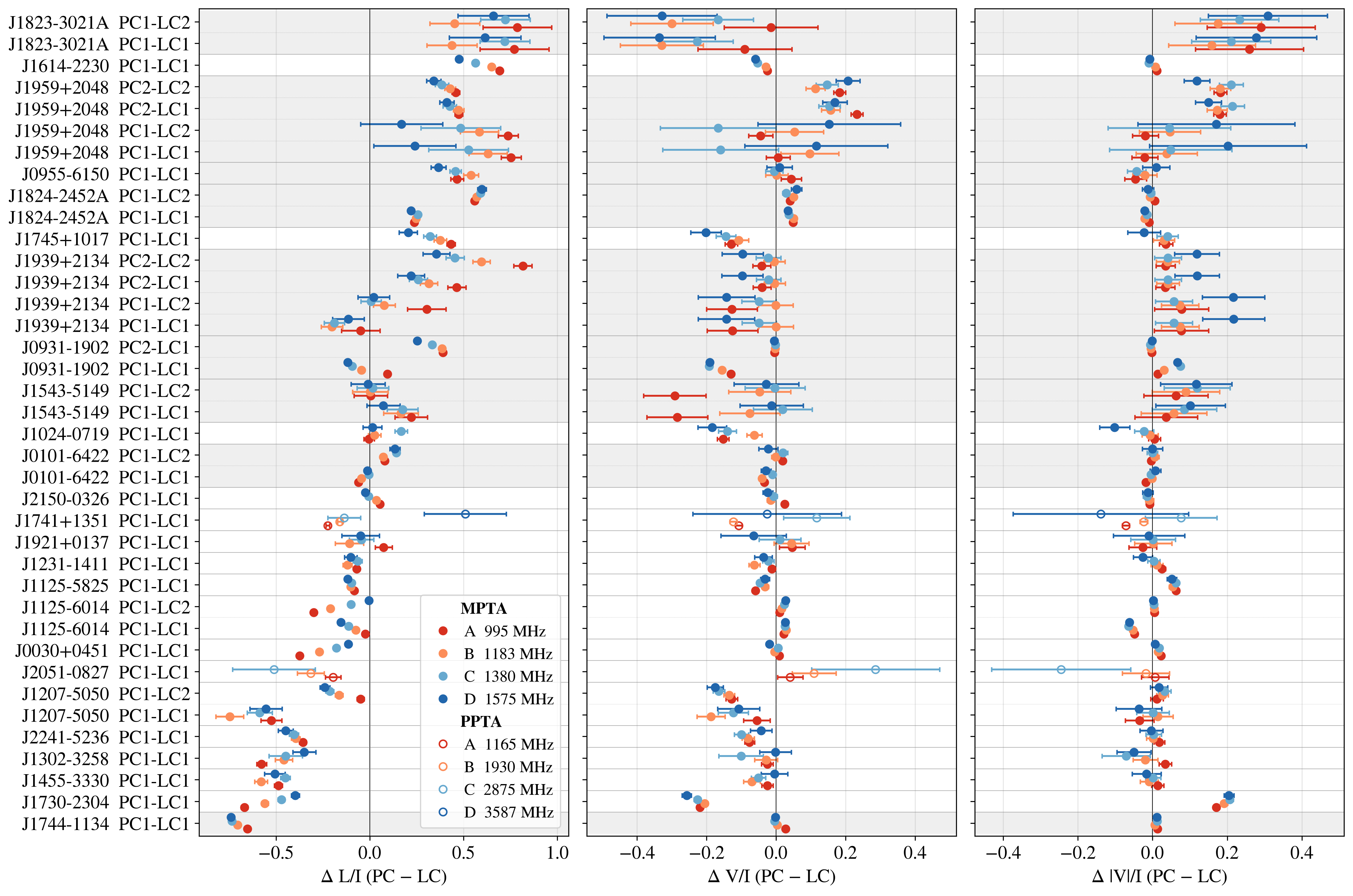}
\caption{The difference between the PC and LC component polarisation fractions in four subbands (with lowest frequencies shown in red and highest in blue). 
The first column shows linear polarisation fraction $\Delta L/I$, the second column shows circular polarisation fraction $\Delta V/I$, and the third column shows the absolute value of the circular polarisation fraction $|\Delta V|/I$.
Note that the MPTA and PPTA centre frequencies are different (as marked in the legend). The shaded regions mark pulsars whose LC components are brighter than their PC counterparts, as they constitute a separate, distinctive group (see text for discussion).}
\label{fig:fractions_all}
\end{figure*}

The LC components, however, show a markedly different distribution. First of all, pulsars with only LC emission have steeper spectra with a median of $-2.54$, although the distribution is broad spanning from about $-1$ to $-5$. The $\rm LC_b$ components also cover a wide range of values. Notably, nearly all circled pulsars have very steep spectra with $\alpha \lesssim -3$. The median across the whole group is similar to the PC components with $\alpha = -2.05$, however after excluding the few circled pulsars, $\alpha$ becomes shallower at $-1.57$. 

For the 37 pulsars exhibiting LC emission (either as the only type present or along with PC counterparts), there are 14 pulsars (40\%) with component spectra steeper than $-2.5$ and 21 (60\%) pulsars whose components' $\alpha$ are flatter than this value. This is in contrast to the PC population where 80\% of pulsars have $\alpha$ shallower than $-2.5$. Although our sample is too small to confirm that a bimodal distribution of $\alpha$ in the LC components is statistically significant\footnote{We test bimodality with a Gaussian mixture model, comparing one- and two-component fits. The Bayesian information criterion difference $\Delta \rm BIC = -5.9$ shows that the two-component model is not preferred.}, the properties of pulsars with LC emission, which we discuss in Section~\ref{sec:peculiar}, and Section~\ref{sec:spectra_discuss}, support this interpretation. 

We compare the PC-only and LC-only spectral index distributions using a two-sample Kolmogorov--Smirnov test, which gives the $p$-value of 0.019, corresponding to $\sim2.3\sigma$ evidence that the two samples are drawn from different distributions. Comparing all PC and LC components we obtain a similar result ($p$-value of 0.015, $\sim2.4\sigma$). 
The PC and LC samples in this comparison are not fully independent, since pulsars with both component types contribute to both. We note however, that for the 15 pulsars with only a single PC and a single LC component, the spectral indices of the two components show no significant correlation (Spearman rank correlation coefficient $\rho = 0.06$, and its p-value of $p=0.82$). The result is therefore consistent with the two components arising in different emission regions and suggesting that this dependence has little effect on the test.  

\subsection{Polarisation measurements}

Figure~\ref{fig:fractions_all} shows the difference in polarisation fractions between the PC and LC components for pulsars that show both. 
The first panel shows linear polarisation fraction $\Delta L/I$, the second panel shows circular polarisation fraction $\Delta V/I$, and the third panel shows the absolute value of the circular polarisation fraction $|\Delta V|/I$.
Because the fractions often evolve strongly with frequency, we report the results in four subbands (centre frequencies are listed in the legend). 

We see two groups of $\Delta L/I~(PC-LC)$ clusters away from zero: one at negative values and one at positive values. Interestingly, pulsars for which the LC components are brighter than the PC components (highlighted with grey shading), have linear polarisation fractions lower than their PC components (in addition to having steeper spectra). 

\begin{figure*}
\centering
\includegraphics[scale=0.52]{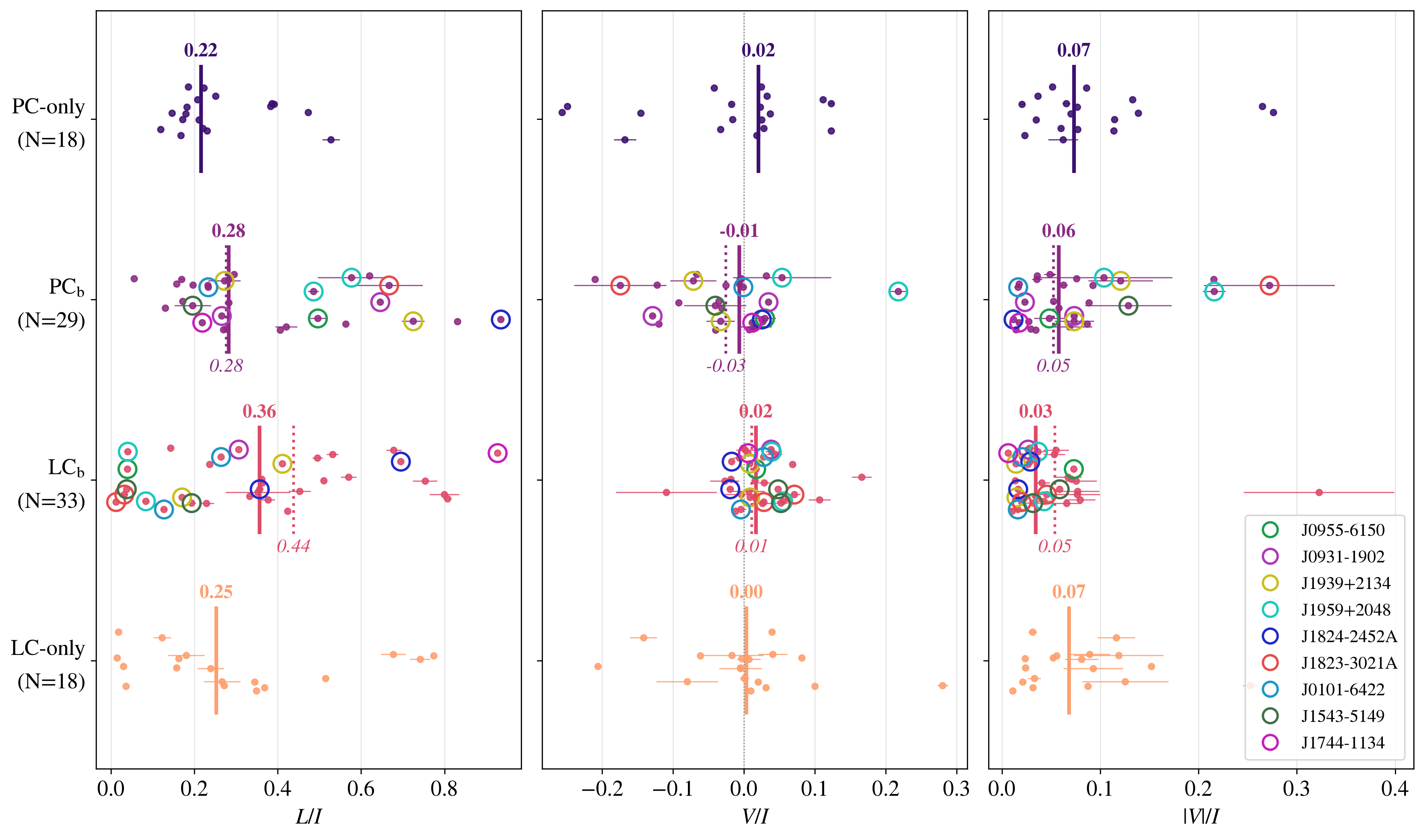}
\caption{Frequency-averaged polarisation fractions plotted for all components separately in the four groups: two groups where only one type of emission is present (PC-only and LC-only), and two groups where both types are present within a single pulsar with each component reported separately ($\rm PC_b$ and $\rm LC_b)$. The vertical lines show the median value in each group: solid accounts for all pulsars, while dotted is calculated after excluding the circled ones. $N$ denotes the number of components in each group.}
\label{fig:polfra_categories}
\end{figure*}

In general, the difference in linear polarisation fraction can be as large as $\sim$85\%. Interestingly, circular polarisation seems to vary much less between the two components. The maximum difference of V/I reaches $\sim$25\%.
However, the median difference across all pulsars is close to 0. 

The frequency evolution of the fractional polarisation can differ significantly between the two components. We suggest that each pulsar fits into one of the following categories:\\
\begin{itemize}
    \item \textbf{No frequency evolution.}
    There may be an offset in the absolute value of the fractional polarisation in the two components, but it stays roughly constant as a function of frequency (examples: PSRs J0101$-$6422, J1455$-$3330, J1823$-$3021A, J1824$-$2452A and J2241$-$5236). \\

    \item \textbf{Similar frequency evolution.}
    The linearly polarized fraction varies with frequency similarly in both components (examples: PSRs J1125$-$5825 and J1231$-$1411). \\

    \item \textbf{Different frequency evolution.}
    The most interesting and also the most populated subgroup. The two components behave differently, i.e., the polarisation fraction increases in one component and decreases in the other.  \\
\end{itemize}

In the last subgroup, there are some pulsars for which the LC emission changes with frequency to a much greater extent than for the PC component, which stays roughly constant.
For example, in PSR J0030+0451 the PC component is approximately 0.25 across the whole MPTA band, whereas the LC component decreases steeply from 0.7 to 0.35. Observations from the PPTA show that above 2~GHz, polarisation fractions of the two components are at the same level. Other pulsars showing similar behaviour are: PSR J1024$-$0719, PSR J1302$-$3258, PSR J1730$-$2304, and PSR J2051$-$0827. For two pulsars, PSR J0955$-$6150 and PSR J1745+1017, it is the LC component which is stable and the PC component is evolving in frequency. In these two cases, the LC component has much lower linear polarisation fraction than the PC component. Detailed plots of frequency-resolved polarisation fractions in eight subbands for each pulsar are available as supplementary material.   

Figure~\ref{fig:polfra_categories} shows frequency-averaged polarisation fractions for each of the four component groups: PC-only, LC-only and $\rm PC_b$ and $\rm LC_b$. Two features stand out. First, the circular polarisation fraction is consistent with zero in all groups. Second, the linear polarisation fraction is generally higher in the $\rm LC_b$ group, whereas LC-only components tend to be less linearly polarised, closer to the PC-population. The LC-dominated pulsars show a clear pattern: high linear polarisation fraction in their PC components and lower values in the LC counterparts. Interestingly, we observe strong frequency evolution of linear polarisation fractions of the LC components of these nine pulsars (as opposed to all other categories which stay nearly identical to their mean reported in Fig.~\ref{fig:polfra_categories}). The dotted medians of the $LC_b$ category change from 0.52 to 0.38 between the MeerKAT bands A and D (an analogue of Fig.~\ref{fig:polfra_categories} in each of the four bands is included with the supplementary material).  

\section{Discussion}\label{sec:discussion}

\subsection{When the LC emission dominates the PC emission}\label{sec:peculiar}
In the majority of cases, the LC components have lower amplitudes, shallower spectra and higher linear polarisation fractions than their PC counterparts. There are, however, nine pulsars which break this pattern. They are marked with shaded regions in Figure~\ref{fig:fractions_all}, and circled in Figure~\ref{fig:alpha_all} and Figure~\ref{fig:polfra_categories}. The one property common to all nine is that their LC components are brighter than their PC counterparts (for PSR J1824-2452A only below $\sim$1.2~GHz). Their spectral and polarimetric properties are shared by most, but not all. In seven of the nine, the LC components are steeper than the PC (indeed much steeper than the general pulsar population).
Seven also have LC components with lower linear polarisation fractions; and finally, in six of the nine the magnetic field strength at the light cylinder is particularly high with $\rm log_{10}(B_{\rm LC}/G)>5$. 

Strikingly, the LC-only pulsars have the highest $B_{\rm LC}$ in our sample, whereas the PC-only have the lowest (with median values of $\rm log_{10}(B_{\rm LC})=5.20$ and 4.41, respectively). Pulsars with both types of emission lie in between with median value of $\rm log_{10}(B_{\rm LC})=4.71$, but six of the nine LC-dominated pulsars overlap with the LC-only distribution. These pulsars therefore resemble the LC-only group not only in $\rm B_{\rm LC}$ but also in their polarimetric and spectral properties. We conclude that the properties of the LC components depend not only on geometry, but also on $\rm B_{\rm LC}$, with stronger fields producing more prominent LC emission. 

Three pulsars (PSRs J0101$-$6422, J0931$-$1902 and J1744$-$1134) do not fit this picture: their low $\rm B_{\rm LC}$ places them closer to the PC-only sample. The reason why is unclear, but a few possible explanations include specific geometry, propagation effects, overlapping emission or component misclassification. We also note, that four of the nine pulsars, whose $\rm log_{10}(B_{\rm LC}/G)>5$, are known giant pulse emitters (PSRs J1939+2134, J1959+2048, and the two globular cluster objects J1823$-$3021A and J1824$-$2452A). We surmise that PSRs J0955$-$6150 and J1543$-$5149 may also emit giant pulses; high time resolution observations of these pulsars are warranted. In terms of geometry, only three of the nine pulsars (PSRs J0955$-$6150, J1939+2134 and J1959+2048) have estimates of the magnetic inclination and the viewing angle from rotating vector model fits to their PC components \citep{Kramer25}. All three have large magnetic inclinations and viewing angles, suggesting that they may be nearly orthogonal rotators.   

\begin{figure}
\centering
\includegraphics[width=\columnwidth]{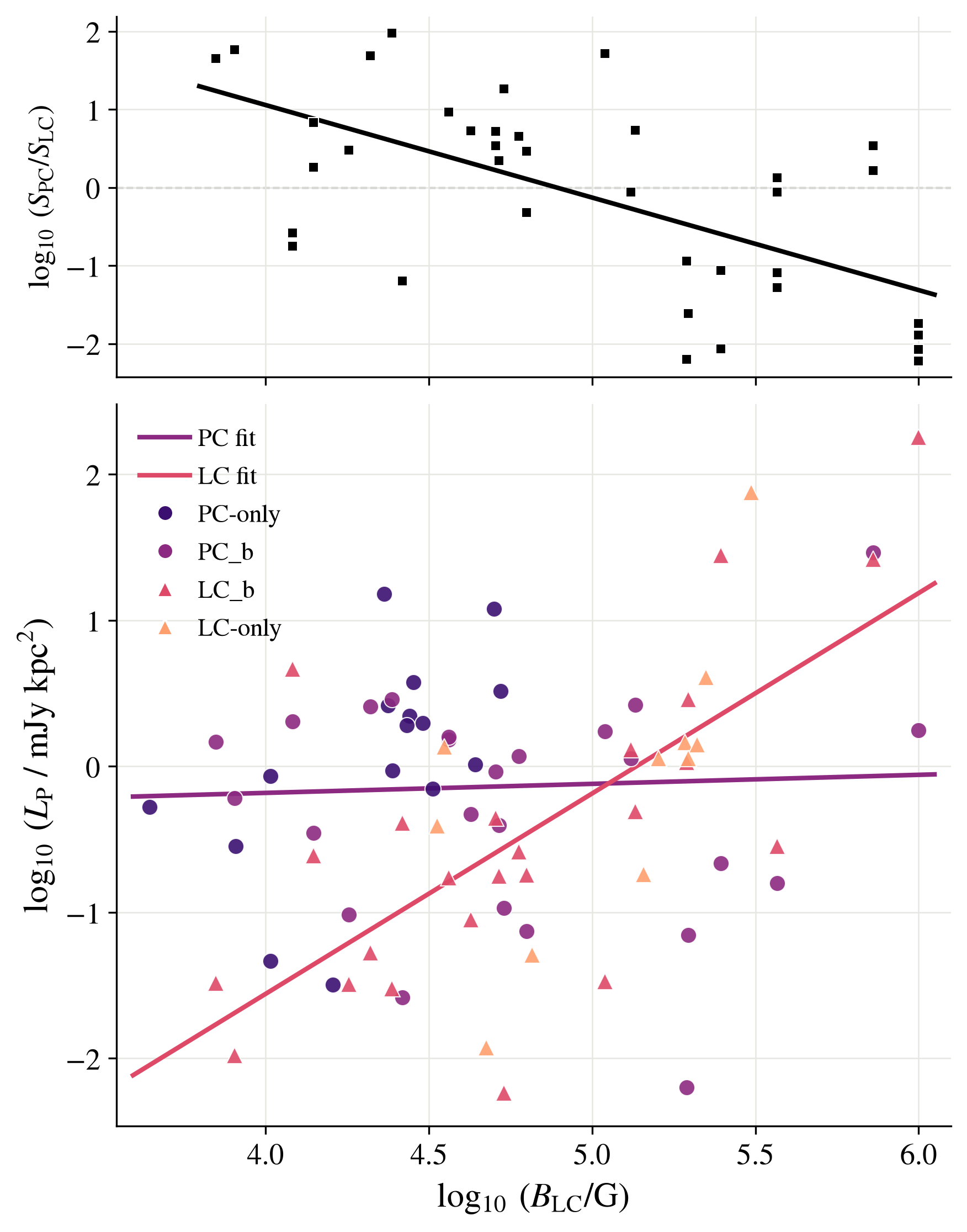}
\caption{Top: ratio of the period-averaged flux densities at 1.4~GHz of PC and LC emission (one point per pulsar) as a function of $B_{\rm LC}$. Bottom: pseudo-luminosity $L_P$ at 1.4~GHz summed over components of each component type (one point per pulsar per component type) as a function of $B_{\rm LC}$. Solid lines in both panels show unweighted least-square fits (for all PC and all LC components).}
\label{fig:lpvsblc}
\end{figure}

Further, we investigate the relation of flux density and pseudo-luminosity of PC and LC components with the magnetic field strength at the light cylinder $B_{\rm LC}$.
The top panel of Figure~\ref{fig:lpvsblc} shows period-averaged flux density ratio, $\rm log10(S_{PC}/S_{LC})$, for pulsars which emit both types of components (if a pulsar has more than one component of each type, we plot each pair's ratio separately). Fitting a least-squares line gives a negative slope of $-1.19\pm 0.38$. Additionally, we obtain a Spearman rank correlation coefficient $\rho = -0.61$ ($p$-value of $\rm p=0.003$). As some pulsars may contribute more than one pair, the data are not independent. We therefore estimate the uncertainty of the slope and calculate a $p$-value with $10^5$ random bootstrap pulsar resamples and random permutations of $B_{\rm LC}$, respectively.

The bottom panel of Figure~\ref{fig:lpvsblc} shows the pseudo-luminosity, $L_P$, as a function of $B_{\rm LC}$. 
The most striking feature is the difference between how the pseudo-luminosity of PC and LC components changes with $B_{\rm LC}$. For the PC emission the slope is consistent with zero: $0.06\pm0.23$ ($\rho=0.04$; $p$-value of 0.8). Moreover, we find that this correlation is nearly identical when we consider the spin-down power, $\dot{E}$, instead of $B_{\rm LC}$ (slope $-0.06\pm0.16$, $\rho = 0.05$, $p$-value of 0.8). This agrees with weak or absent dependence of radio luminosity on spin-down power for the general pulsar population \citep{Karastergiou24}. 
In contrast, LC emission shows a strong correlation with $B_{\rm LC}$, with a positive slope of $1.37\pm0.26$ ($\rho=0.65$ and $p$-value of $2.4\times10^{-5}$). 

As the top panel compares component pairs within individual pulsars, the correlation is independent of the pulsar distance, which is one of the two main uncertainty sources in the bottom panel. The second source of uncertainty comes from the fact that pseudo-luminosity does not take into account the solid angle into which the emission is beamed. \cite{Karastergiou24} account for it by assuming a circular beam the size of which scales with the size of the polar cap, making the correction period-dependent. We deliberately do not apply such a correction here.
While it may be appropriate for the PC components, LC components arise from a different emission mechanism, and the shape and solid angle of their beams are unknown. Further consideration of the two effects is needed to confirm the true significance of the observed correlation. This will be particularly important to establish a link between the observed and theoretically predicted properties, for example, intrinsic component luminosities and their emission efficiencies.  

\subsection{Spectral indices}\label{sec:spectra_discuss}
Spectral indices vary strongly across the pulse phase, with sharp changes often coinciding with the parts of the profile that evolve most with frequency \citep{Dai15,Curylo26}. However, even when these variations are averaged over each component, the LC and PC components tend to have different spectral indices. 
As shown in Section~\ref{sec:spectra_results} and the histograms in Figure~\ref{fig:alpha_all}, the spectral indices of PC components follow a roughly Gaussian distribution centred near $-1.9$. This is in-line with a larger study of both millisecond and normal pulsars \citep{Gitika23, Karastergiou24}. However, the $\alpha$ distribution for LC components is considerably wider, possibly even bimodal, with a considerable fraction of components having $\alpha < -2.5$. 

Above we described LC-dominated pulsars with such steep spectra. A further eight pulsars from our sample with LC-only radio emission can be added to that list. In addition to their steep spectra, these pulsars are also weakly linearly polarised. Four pulsars (PSRs~J1902$-$5105, J1513$-$2550, J1035$-$6720 and J1921+1929) have two components widely separated in phase. Apart from the lack of a PC component they strongly resemble PSRs~J1939+2134 and J1959+2048. The remaining four have single-peaked gamma-ray profiles, similar to PSR~J0931$-$1902. A further striking feature of the 14 pulsars with steep spectra is that 11 of them fill the top 12 positions in a list ordered by $B_{\rm {LC}}$. 

\begin{figure}
\centering
\includegraphics[width=\columnwidth]{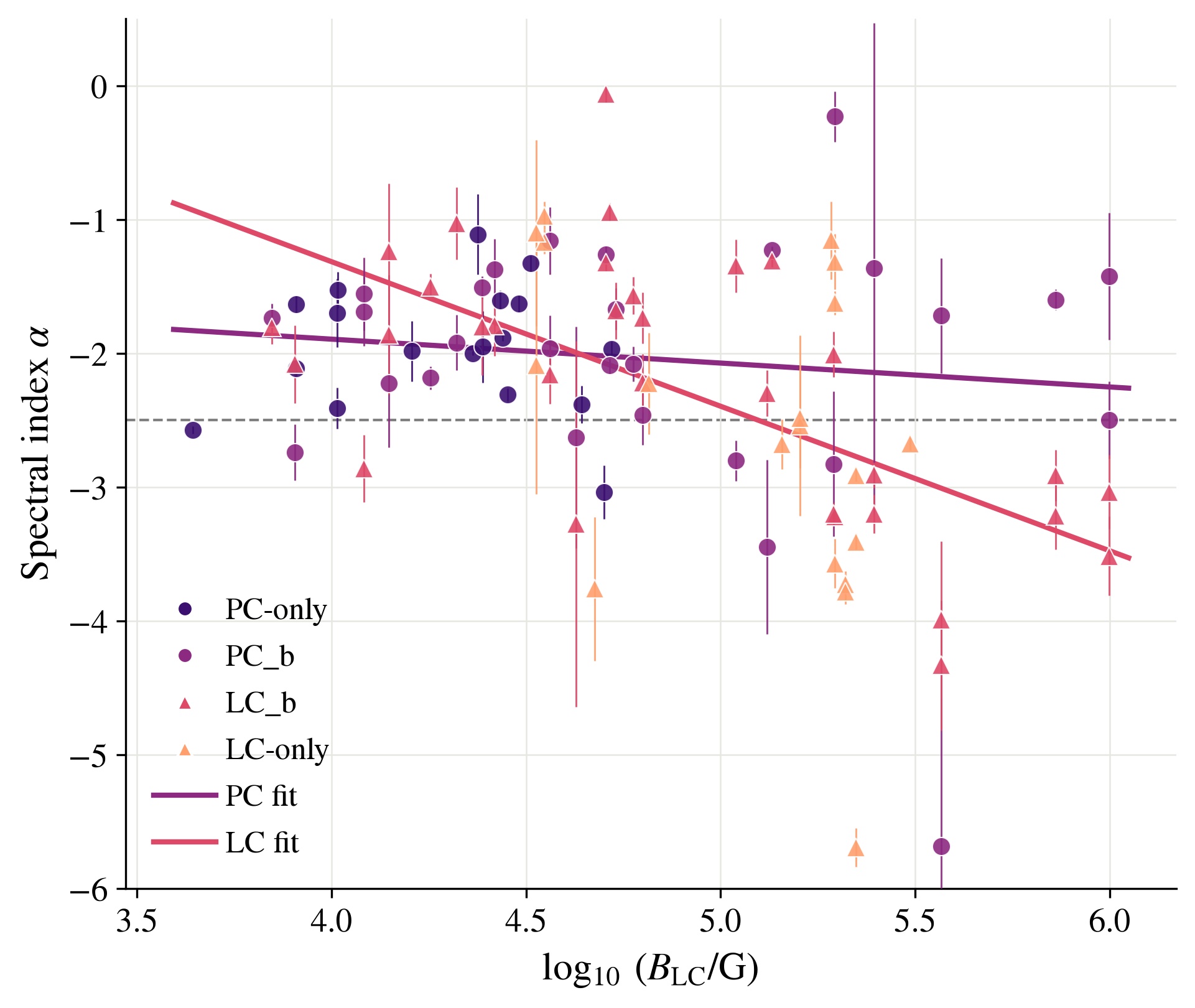}
\caption{Spectral index as a function of $B_{\rm LC}$. Solid lines are unweighted leasts-square fits per component type (all PC and all LC).}
\label{fig:alphavsblc}
\end{figure}

Figure~\ref{fig:alphavsblc} shows the spectral indices of PC and LC components as a function of $B_{\rm LC}$. 
The PC components show no correlation (slope $-0.18\pm0.27$, $\rho=0$; $p$-value of 0.99). In contrast, the LC  
spectral index decreases significantly with $B_{\rm LC}$, with a slope of $-1.08\pm0.25$, $\rho=-0.61$ and $p$-value of $1.4\times10^{-4}$. Unlike 
$L_P$ the spectral index is independent of distance and of the beaming fraction. A dropout analysis further shows that no single pulsar drives the correlation. Excluding the nine LC-dominated pulsars also leaves the slope unchanged although the significance decreases ($\rho=-0.48$, $p=0.014$). 

There is therefore good evidence for two types of LC components, with a likely transition occurring at $\rm log_{10}(B_{\rm LC}/G) \sim 5$. Member of the first class have spectral indices similar to but somewhat flatter than their PC counterparts and a high degree of linear polarization. Members of the second class have steep spectra and a low level of linear polarization. The second class is populated by pulsars with high $B_{\rm LC}$, possibly with near-orthogonal geometry. Similar ideas were put forward in \cite{Espinoza13} on a smaller sample of pulsars and based on phase-averaged values, i.e., with no component separation as presented here. At the time of that paper, however, the preferred location for the gamma-ray emission was the slot-gap, which was difficult to reconcile with the alignment with the radio components in some MSPs. This alignment is now better understood in the context of current sheet models.

We speculate that discovering further fast-spinning, high $B_{\rm LC}$ pulsars is best achieved at low radio frequencies due to their steep spectral indices from their LC emission and seemingly weak PC emission. 
Two MSPs discovered by LOFAR (PSRs J0952$-$0607 and J1552+5437) have fast spin periods, high $B_{\rm LC}$, steep spectra and aligned radio and gamma-ray emission. If sub-millisecond period pulsars exist \citep{Tauris26}, perhaps these have even more extreme spectral indices. We await the low-frequency pulsar survey with the Square Kilometre Array \citep{Keane25} to test these hypotheses.

\subsection{Polarisation fractions}
Our results show that the linear polarisation fraction differs considerably between the two disjoint components in the majority of studied pulsars. In the picture supported by global kinetic simulations, the two components are expected to be produced as different wave modes: the pair discharge above the polar cap generates superluminal O-mode waves \citep{Philippov20}, whereas plasmoid mergers in the current sheet emit $X$-mode (fast magnetosonic) waves \citep{Lyubarsky19, Philippov19, Bransgrove23}. The mode leaving the emission region is, however, not necessarily the one we observe. Propagation through the magnetospheric plasma induces mode conversion, and the $X$-mode of the observed polar cap emission is thought to arise from such propagation effects \citep{Philippov22, Dai26}. No equivalent studies exist yet for the LC emission, which leaves an important gap. 

A high linear polarisation fraction in the LC components may indicate that their emission is dominated by a single mode, since an incoherent mixture of two orthogonal modes can reduce the net linear polarisation. Beyond the light cylinder, the waves may interact less with the magnetospheric plasma than inside it, so propagation effects such as mode conversion and refraction could be weaker, preserving the dominance of a single mode, presumably the $X$-mode.

The frequency evolution of the linear polarisation also differs between the PC and LC components. We speculate that this behaviour might be related to the fact that the two modes have different refractive indices. The $X$-mode propagates as in vacuum, whereas the superluminal O-mode is refracted, more strongly at lower frequencies \citep{Philippov22}. A different mode content of the PC and LC components could therefore lead to their distinct frequency evolution of $L/I$. 

\section{Challenges}\label{sec:challenges}
The current-sheet plasmoid model makes predictions that our observations of the two LC component classes only partially follow. In that model, coherent emission comes from plasmoid mergers within 1-5 light cylinder radius, with magnetic reconnection being most turbulent close to the light cylinder \citep{Cerutti17, Lyubarsky19, Philippov19}. It escapes as fast magnetosonic (X-mode) waves through a striped wind whose field is mostly toroidal. If the polarisation freezes there (as plasma becomes too thin), the electric field vector should lie along the sky-projected spin axis and not depend on rotational phase. Some LC components do show this in their flat position angles (for example in PSRs J1939+2134, J1730-2304), but for the majority of pulsars in our sample position angle swings are complex or steep (plots for all pulsars are available as supplementary material). Incoherent synchrotron models of the gamma-ray emission from the current-sheet already predict non-flat position angle swings and depolarisation at the caustics \citep{Petri05,Cerutti16}.
However, such predictions have never been made for the coherent radio emission originating from beyond the light cylinder. We regard this as the key open problem for theoretical models. 

Further complications are related to the apparently bimodal distribution of spectral indices of the LC components. As shown by \cite{Cerutti17, Lyubarsky19, Philippov19}, current-sheet becomes thicker with decreasing $B_{\rm LC}$ and further out from the light cylinder. This also results in plasmoids being larger, which pushes radio emission towards lower frequencies. Moreover, \cite{Philippov19} estimated that the radio emission from merging plasmoids should follow a power law with $-2.5 \lesssim \alpha \lesssim -2$, steeper than the average spectrum of the general pulsar population. This is broadly consistent (yet still somewhat flatter) with the steep spectrum and high $B_{\rm LC}$ of the Crab pulsar, which motivated radio emission models from beyond the light cylinder, and the spectra of our second class of the LC components found in pulsars with high $B_{\rm LC}$. However, the low linear polarisation of this subclass is not expected from fast magnetosonic waves and requires additional depolarisation, e.g., by caustics \citep{Cerutti16} or propagation effects. More puzzling still, at least three of the high $B_{\rm LC}$ pulsars are likely nearly orthogonal rotators. This is in tension with simulations showing that the fraction of the spin-down power dissipated in the current sheet decreases with magnetic inclination from  $\sim$15\% for an aligned rotator to $\sim$2\% for an orthogonal one \citep[][and references therein]{Philippov22}.   

Conversely, the first subclass (shallow spectra, high linear polarisation and lower $B_{\rm LC}$)  matches the expected polarisation but its spectra are flatter than predicted and its $B_{\rm LC}$ lies below the $10^5$\,G threshold proposed for the LC emission \citep{Lyubarsky19}. It remains unclear whether these discrepancies arise from geometry (magnetic inclination and/or viewing angle), propagation effects, or both, or whether the $10^5$\,G threshold is simply too conservative. 

Alternatively, \cite{Bransgrove23} show that coherent radio emission can also be generated as a return current discharge close to but inside the light cylinder in the outer magnetosphere, possibly also producing emission aligned in phase with the gamma-rays. It may therefore be possible that the low $B_{\rm LC}$ components correspond to this emission site instead of being generated in the current sheet. Further theoretical work, in particular predictions of the spectra and polarisation of coherent radio emission from different emission regions, which account for the geometry and propagation effects, is therefore needed to explain the two subclasses of LC components. 

\begin{figure}
\centering
\includegraphics[width=\columnwidth]{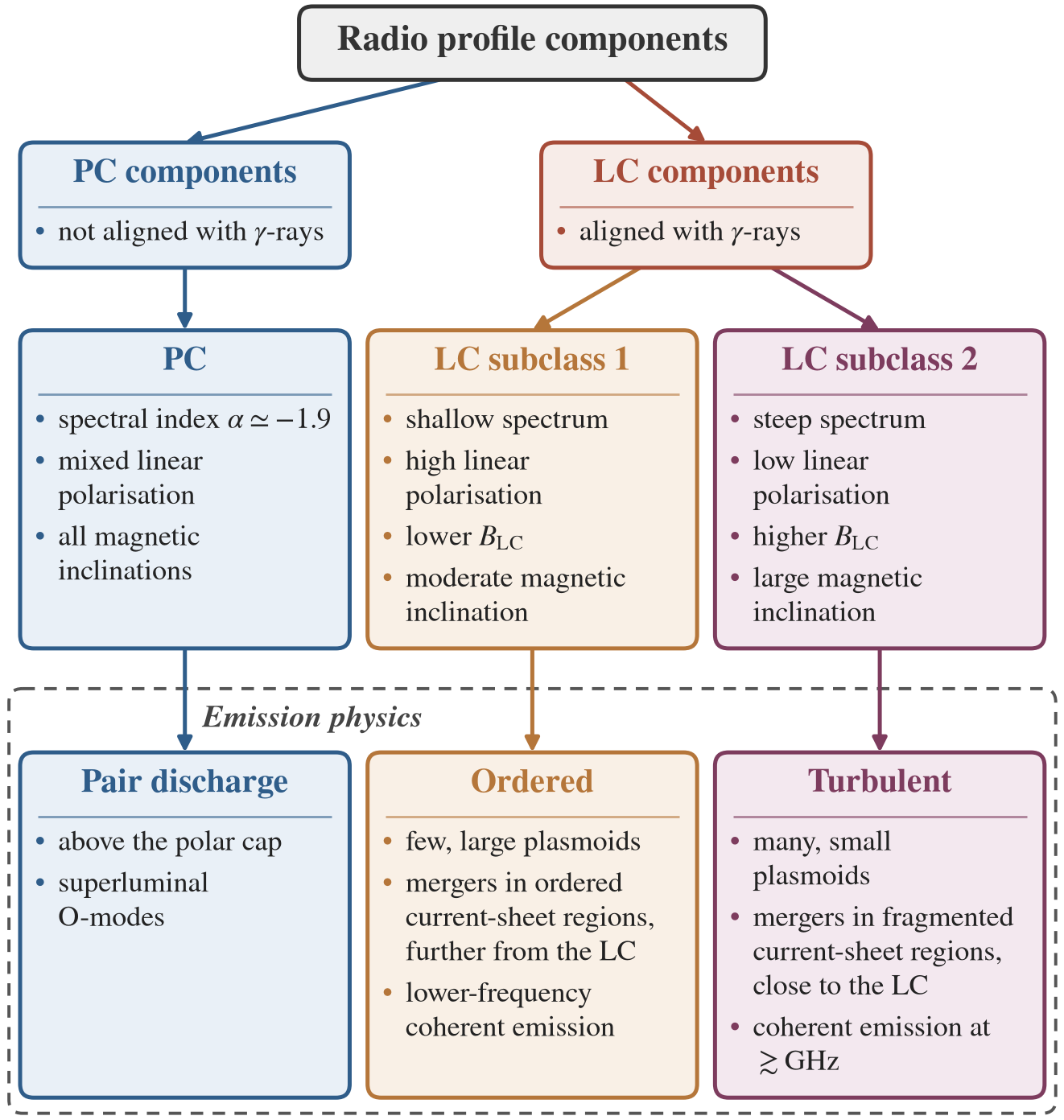}
\caption{Schematic summary of the radio profile components: PC from the polar cap and two subclasses of LC from beyond the light cylinder. The top of the figure represents the observed properties, whereas the three bottom cells show possible emission mechanisms that remain speculative.}
\label{fig:emission_summary}
\end{figure}

We summarise our findings with a flowchart presented in Fig.~\ref{fig:emission_summary}. The top panel differentiates the observed properties of two types of components: PC emission originating above the polar cap and the two subclasses of LC emission from beyond the light cylinder. We speculate that these properties lead to two potential emission mechanisms: pair discharge for the PC components and two variants of the plasmoid merger model, which we discuss above.

\section{Conclusions}\label{sec:conclusions}
We have studied spectral and polarimetric properties of 53 millisecond pulsars whose radio emission may originate from two distinct regions: near the polar cap and beyond the light cylinder, co-located with gamma-rays. By analysing the two types of components separately for the first time, we were able to reveal their distinctive properties. 

In particular, we showed that the PC and LC components are characterised by different spectral indices and linear polarisation fractions. Properties of the PC components resemble those of the general pulsar population with a roughly Gaussian distribution centred around -1.9, and band-averaged linear polarisation fractions of $\sim$20\%. In contrast, the distributions of both spectral indices and polarisation fractions for the LC components are much wider, possibly even bimodal. We identify two classes of LC emission. In the first class, the LC components are fainter, have shallower spectra and higher linear polarisation fractions than their PC counterparts. In the second class, LC components are bright, have exceptionally steep spectral indices and very low levels of linear polarisation. 

Most importantly, both the pseudo-luminosity and the spectral index of the LC components correlate strongly with $B_{\rm LC}$, whereas correlations for the PC components are negligible. We regard these results as the most significant evidence to date for the distinct emission mechanisms of the two types of components. While the pseudo-luminosity correlation still requires the different PC and LC beaming fractions to be accounted for, the negative correlation of the spectral indices is robust and not driven by any particular subset of our sample of pulsars.

We argue that the observed differences between the PC and LC components are broadly consistent with predictions from numerical simulations. In this picture, the two components are produced by different mechanisms, which generate radio waves with different mode content. The different region of their origin also means that the emission is subject to different propagation effects. In addition, properties of the LC emission is expected to depend on the magnetic field strength at the light cylinder. These predictions are reflected in different linear polarisation fractions, frequency evolution and spectra of the two components. The observed separation of LC components into two classes, however, poses a challenge to a simple plasmoid merger model. 

Confirming and understanding these findings will require a larger sample of pulsars, together with further simulations to test whether the observed properties can be reproduced numerically. Future surveys with the Square Kilometre Array are expected to discover many new pulsars, in particular, the low-frequency searches will be well suited to finding underrepresented population of LC-emitting pulsars.

%%%%%%%%%%%%%%%%%%%%%%%%%%%%%%%%%%%%%%%%%%%%%%%%%%

\section*{Data Availability}
This paper is accompanied by online supplementary material consisting of phase- and frequency-resolved plots of pulse profiles, spectra, polarisation fractions and position angles for each of the 53 pulsars.

\section*{Acknowledgments}
We thank Yuri Lyubarski and Alexander Philippov for valuable discussions. 
The MeerKAT telescope is operated by the South African Radio Astronomy Observatory, which is a facility of the National Research Foundation, an agency of the Department of Science and Innovation. Murriyang, CSIRO’s Parkes radio telescope, is part of the Australia Telescope National Facility (https://ror.org/05qajvd42) which is funded by the Australian Government for operation as a National Facility managed by CSIRO. We acknowledge the Wiradjuri people as the Traditional Owners of the Observatory site. This work was completed with support from the Australian Research
Council (ARC) Centre of Excellence CE230100016 and used the OzSTAR national facility at Swinburne University of Technology. KR acknowledges the support from the National Science Center of Poland under Grant No. 2020/39/D/ST1/01632 and by the Minister of Science under the “Regional Excellence Initiative” programme, Project No. RID/SP/0050/2024/1. YL acknowledges the support from Simons Investigator Grant 827103 and the Simons Foundation grant (MP-SCMPS-00001470) to the Simons Collaboration for Extreme Electrodynamics of Compact Sources. HH acknowledges the support from the PRIME programme of the German Academic Exchange Service (DAAD) with funds from the German Federal Ministry of Education and Research (BMBF).


\bibliographystyle{mnras}
\bibliography{example}

%%%%%%%%%%%%%%%%%%%% APPENDIX %%%%%%%%%%%%%%%%%%
\appendix

\section{Notes on measurements quality}\label{app:app1}

A single power law does not describe the spectra of PSRs J1045$-$4509 (PC2), J1125$-$6014 (LC1), J1745+1017 (both components), and J1939+2134 (PC1). In addition, the spectrum of PSR~J2241$-$5236 flattens above $\sim$2.4,GHz, as previously reported by \cite{Curylo26} ($\alpha_1 = -2.58(11), \alpha_2=-1.66(7)$). 

For a small number of components, the spectral index could not be determined because of the signal being too low or there were too few observations. In the MeerKAT sample, LC1 of PSR J0751+1807 is below our detection threshold. The other four MeerKAT pulsars without a measurement are PSRs J1302$-$3258, J1312+0051,  J1741+1351, and J2051$-$0827. All four have relatively low dispersion measures ($<$30\,pc\,cm$^-3$), so their flux densities are likely strongly modulated by scintillation. The resulting scatter is comparable to the flux densities themselves, which makes the fits highly uncertain. In the case of PSR~J1125$-$6014, LC1 shows a spectral turnover at $\sim$1300\,MHz in both the MPTA and PPTA datasets. It is unclear whether this is intrinsic or a measurement bias. A power law fit above the break gives  $\alpha$ $\sim -0.3$ to $-0.5$ for both telescopes. In the PPTA sample, the limiting factor is sensitivity: LC1 of PSR~J2150$-$0326 and LC2 of J1902$-$5105 are very faint with signal-to-noise ratios of only $\sim7$ and 4, respectively. In the case of PSR~J1939+2134, observations from PPTA suffer from severe RFI in the lowest frequency band. As a result, PC1 cannot be measured, and the indices of the other three components are likely flatter than their true values. Restricting the fit to frequencies above 1.3\,GHz gives steep spectra consistent with the MPTA measurements. 

\section{Table data}\label{app:table}

\begin{table*}
\caption{Summary of parameters for the 53 analysed pulsars. Pulsars are classified by the type of emission components present: PC (PC components only), LC (LC components only), or B (both PC and LC components). Period $P$ and spin down energy $\rm log(\dot{E})$ are from the ATNF Pulsar Catalogue. The last three columns report the measured spectral indices for each of the components separately and the number of observations, respectively. Observations come from the MPTA, unless marked otherwise.}
\label{tab:psr_table}
\begin{tabular}{lcccccccccc}
\hline
PSR & Class & $\rm{logB_{\rm LC}/G}$ & $\rm \log\dot{E}$ & $P$ & PTA & $\alpha_{\rm PC}$ & $\alpha_{\rm LC}$ & $N_{\rm obs}$ & & \\
 & &  & (erg\,s$^{-1}$) & (ms) &  & & & & & \\
\hline
\mr{J0030+0451} & \mr{B} & \mr{4.3} & \mr{33.54} & \mr{4.87} & MPTA  & $-2.186(88)$ & $-1.503(96)$ & 162 & & \\
                &        &            &            &           & PPTA  & $-2.148(50)$ & $-1.608(66)$ & 116 & & \\
J0101$-$6422 & B & 4.8 & 34.08 & 2.57 &  & -2.464(224) & -1.735(191), -2.223(218)  & 151  &  &  \\
J0610$-$2100 & LC & 4.5 & 33.93 & 3.86 &  & -- & -1.168(89), -0.972(103)  & 183 &  &  \\
\mr{J0711$-$6830} & \mr{PC} & \mr{4.2} & \mr{33.55} & \mr{5.49} & MPTA & -1.986(225) & -- & 185 &  &  \\
                  &         &            &            &           & PPTA & -2.059(54)  & -- & 294 &  &  \\
J0751+1807 & B & 4.6 & 33.86 & 3.48 &  & -1.159(252) & -- & 6  &  &  \\
J0931$-$1902 & B & 4.1 & 33.16 & 4.64 &  & -1.557(272), -1.690(258) & -2.862(250) & 168 &  &  \\
J0955$-$6150 & B & 5.3 & 34.85 & 2.00 &  & -0.232(188) & -3.222(42) & 188 &  &  \\
\mr{J1017$-$7156} & \mr{PC} & \mr{4.7} & \mr{33.83} & \mr{2.34} & MPTA & -1.972(58) & -- & 200 &  &  \\
                  &         &            &            &           & PPTA & -2.104(34) & -- & 303 &  &  \\
\mr{J1024$-$0719} & \mr{B} & \mr{4.3} & \mr{33.73} & \mr{5.16}  & MPTA & -1.922(207) & -1.031(270) & 182 &  &  \\
                  &        &            &            &            & PPTA & -1.914(90)  & -1.021(191) & 98 &  &  \\
J1035$-$6720 & LC & 5.2 & 34.89 & 2.87 &  & -- & -2.682(185) & 8  &  &  \\
\mr{J1045$-$4509} & \mr{PC} & \mr{3.9} & \mr{33.22} & \mr{7.47} & MPTA & -2.116(55), -1.634(65) & -- & 186 &  &  \\
                  &         &            &            &           & PPTA & -2.126(36), -2.032(65) & -- & 116 &  &  \\
J1125$-$5825 & B & 5.1 & 34.91 & 3.10 &  & -1.229(27) & -1.310(46) & 184 &  &  \\
\mr{J1125$-$6014} & \mr{B} & \mr{4.7} & \mr{33.91} & \mr{2.63} & MPTA & -1.263(60) & -0.063(63), -1.323(67) & 196 &  &  \\
                  &        &            &            &           & PPTA & -1.383(37) & -0.322(37), -1.506(42) & 205 &  &  \\
J1207$-$5050 & B & 4.1 & 33.32 & 4.84 &  & -2.227(479) & -1.862(445), -1.240(508) & 7 &  &  \\
J1231$-$1411 & B & 4.7 & 34.25 & 3.68 &  & -1.670(154) & -1.683(213) & 182 &  &  \\
J1302$-$3258 & B & 4.4 & 33.68 & 3.77 &  & -- & -- & 5 &  &  \\
J1312+0051 & LC & 4.5 & 33.96 & 4.23 &  & -- & --, -2.090(963), -1.101(695) & 5 &  &  \\
J1400$-$1431 & LC & 4.7 & 33.99 & 3.08 &  & -- & -3.762(536)  & 12 &  &  \\
J1431$-$4715 & LC & 5.3 & 34.84 & 2.01 &  & -- & -1.157(292) & 5 &  &  \\
J1455$-$3330 & B & 3.9 & 33.27 & 7.99 &  & -2.741(209) & -2.084(290) & 192 &  &  \\
J1513$-$2550 & LC & 5.3 & 34.95 & 2.12 &  & -- & -3.726(94), -3.782(92) & 28 &  &  \\
J1543$-$5149 & B & 5.3  & 33.87 & 2.06 &  & -2.829(543) & -3.203(82), -2.010(170) & 181 &  &  \\
J1614$-$2230 & B & 4.7 & 34.08 & 3.15 &  & -2.089(66) & -0.947(71) & 187 &  &  \\
\mr{J1643$-$1224} & \mr{PC} & \mr{4.4} & \mr{33.87} & \mr{4.62} & MPTA & -1.886(22) & -- & 167 &  &  \\
                  &         &            &  &  & PPTA & -1.818(12) & -- & 93 &  &  \\
J1653$-$2054 & PC & 4.4 & 33.80 & 4.13 &  & -2.311(48) & -- & 185 &  &  \\
J1708$-$3506 & PC & 4.4 & 33.69 & 4.51 &  & -2.000(18) & -- & 166 &  &  \\
J1719$-$1438 & PC & 4.0 & 33.21 & 5.79 &  & -2.411(153), -1.699(256) & -- & 186 &  &  \\
J1721$-$2457 & PC & 4.5 & 33.71 & 3.50 &  & -1.632(60) & -- & 150 &  &  \\
\mr{J1730$-$2304} & \mr{B} & \mr{3.8} & \mr{33.17} & \mr{8.12} & MPTA & -1.739(106) & -1.807(124) & 181 &  &  \\
                  &        &            &            &           & PPTA & -1.580(76) & -1.804(286) & 93 &  &  \\
\mr{J1741+1351} & \mr{B} & \mr{4.8} & \mr{34.36} & \mr{3.75} & MPTA & -- & --  & 6 &  &  \\
                &        &            &            &           & PPTA & -2.081(131) & -1.571(140) & 52 &  &  \\
\mr{J1744$-$1134} & \mr{B} & \mr{4.4} & \mr{33.72} & \mr{4.07} & MPTA & -1.374(226) &  -1.795(228) & 182 &  &  \\
                &        &            &            &           & PPTA & -1.535(82) & -1.928(59) & 172 &  &  \\
J1745+1017 & B & 4.6 & 33.76 & 2.65 &  & -2.630(827) & -3.3(1.4) & 6 &  &  \\
J1747$-$4036 & LC & 5.5 & 35.07 & 1.65 &  & -- & -2.677(49) & 170 &  &  \\
J1751$-$2857 & PC & 4.5 & 33.87 & 3.91 &  & -1.330(57)  & -- & 181 &  &  \\
J1801$-$1417 & PC & 4.4 & 33.64 & 3.63 &  & -1.605(72) & -- & 180 &  &  \\
J1802$-$2124 & PC & 3.6 & 33.15 & 12.65 &  & -2.575(28) & -- & 177 &  &  \\
J1823$-$3021A & B & 5.4 & 35.92 & 5.4 &  & -- & -3.201(145), -2.910(95) & 18 &  &  \\
\mr{J1824$-$2452A} & \mr{B} & \mr{5.9} & \mr{36.35} & \mr{3.05} & MPTA & -1.810(104) & -3.483(134), -3.864(182) & 16 &  &  \\
                   &        &            &            &           & PPTA & -1.601(77)  & -2.915(190), -3.214(252) & 24 &  &  \\
J1843$-$1113 & LC & 5.3 & 34.78 & 1.85 &  & -- & -1.625(88), -3.572(183), -1.318(207) & 180  &  &  \\
J1858$-$2216 & LC & 4.8 & 34.04 & 2.38 &  & -- & -2.228(381) & 9 &  &  \\
\mr{J1902$-$5105} & \mr{LC} & \mr{5.3} & \mr{34.84} & \mr{1.74} & MPTA & -- & -2.913(49), -5.695(146), -3.409(57) & 204 &  &  \\
                  &         &            &            &           & PPTA & -- & -2.947(38), -4.67(1.39), -3.622(70) & 101 &  &  \\
J1911$-$1114 & PC & 4.6 & 34.06 & 3.63 &  & -2.384(139) & -- & 148 &  &  \\
J1921+0137 & B & 5.1 & 34.69 & 2.50 &  & -3.450(653) & -2.300(174) & 7 &  &  \\
J1921+1929 & LC & 5.2 & 34.91 & 2.65 &  & -- & -2.542(674), -2.486(374)  & 7 &  &  \\
\mr{J1933$-$6211} & \mr{PC} & \mr{4.4} & \mr{33.54} & \mr{3.54} & MPTA & -1.952(268) & -- & 202 &  &  \\
                  &         &            &            &           & PPTA & -1.763(140) & -- & 172 &  &  \\
\mr{J1939+2134} & \mr{B} & \mr{6.0} & \mr{36.04} & \mr{1.56} & MPTA & -1.424(474), -2.501(287) & -3.039(278), -3.517(294) & 6  &  &  \\
                &        &            &            &           & PPTA & --, -1.150(177) & -2.047(77), -2.638(76) & 42 &  &  \\
\hline
\end{tabular}
\end{table*}

\begin{table*}
\contcaption{}  
\begin{tabular}{lcccccccccc}
\hline
PSR & Class & $\rm{\log B_{\rm LC}/G}$ & $\rm{\log\dot{E}}$ & $P$ & PTA & $\alpha_{\rm PC}$ & $\alpha_{\rm LC}$ & $N_{\rm obs}$ & & \\
 & & & (erg\,s$^{-1}$) & (ms) &  & & & & & \\
\hline
J1959+2048 & B & 5.6 & 35.20 & 1.61 &  & -5.7(1.4), -1.720(431) & -4.335(487), -3.991(586) & 7 &  &  \\
J2010$-$1323 & PC & 4.0 & 33.13 & 5.22 &  & -1.528(133) & -- & 185 &  &  \\
\mr{J2051$-$0827} & \mr{B} & \mr{4.4} & \mr{33.74} & \mr{4.51} & MPTA & -- & -- & 6 &  &  \\
                  &        &            &            &           & PPTA & -1.508(85) & -1.801(363) & 86 &  &  \\
\mr{J2129$-$5721} & \mr{PC} & \mr{4.7} & \mr{34.20} & \mr{3.73} & MPTA & -3.039(202) & -- & 189 &  &  \\
                  &         &            &            &           & PPTA & -2.741(111) & -- & 203 &  &  \\
\mr{J2150$-$0326} & \mr{B} & \mr{4.6} & \mr{33.87} & \mr{3.51} & MPTA & -1.967(249) & -2.159(219) & 178 &  &  \\
                  &        &            &            &           & PPTA & -2.055(116) & -1.313(431) & 67 &  &  \\
J2229+2643 & PC & 4.4 & 33.36 & 2.98 &  & -1.112(301) & -- & 175 &  &  \\
\mr{J2241$-$5236} & \mr{B} & \mr{5.0} & \mr{34.42} & \mr{2.19} & MPTA & -2.803(150) & -1.349(197) & 237 &  &  \\
                  &        &            &            &           & PPTA & -2.065(58) & -2.018(219) & 277 &  &  \\
\hline
\end{tabular}
\end{table*}

% Don't change these lines
%\bsp	% typesetting comment
\label{lastpage}
\end{document}